# IoT and Enterprise Architecture Synergy: Driving Industrial Process Optimization

Masoud Hayeri Khyavi[1,*], S. Mahmood Nematollah Zadeh[2] and Ali Ahmadi Ahmadabadi[3]

[1] IT Department, ICT Research Institute (ITRC), Tehran, Iran
[2] IT Department, ICT Research Institute (ITRC), Tehran, Iran
[3] EE Student, Shahid Beheshti University, Tehran, Iran

## Abstract

The Internet of Things has emerged as a transformative force, revolutionizing industries by interconnecting devices, data, and processes. In other words, the rapid advancement of the Internet of Things has redefined how industries operate, facilitating the seamless integration of devices, data, and processes. On the other hand, the issue of enterprise architecture is also discussed, which is a comprehensive and integrated approach in line with the organization's strategic planning and macro business policies. This article delves into and focuses on how the Internet of Things and Enterprise Architecture impact industries, and explores the opportunities and challenges presented by this influence, with a specific focus on the Industrial Internet of Things.

## 1. Introduction

Enterprise IoT Architecture pertains to the strategic blueprint and arrangement of an establishment's Internet of Things (IoT) framework. IoT enterprise architecture includes the diverse elements, technological facets, and communication protocols essential for crafting a harmonized and productive Internet of Things framework within a corporate or organizational context. An effectively orchestrated IoT enterprise framework guarantees the harmonious integration of devices, data, applications, and workflows, facilitating the attainment of the organization's overarching goals and objectives.

The widespread integration of IoT technologies has heralded a fresh epoch of ingenuity, fundamentally reshaping the terrain of corporate activities. Through the interlinking of gadgets, systems, and individuals, IoT bestows upon organizations the capacity to surpass conventional limitations, resulting in heightened efficiency, refined decision-making processes, and innovative commercial paradigms. A meticulously designed IoT framework functions as the fundamental building block for realizing these revolutionary results.

The advent of the digital era has brought forth an unparalleled age of interconnectedness, with the IoT serving as a pivotal driver in this transformative shift. The fusion of tangible and virtual domains has spawned a fluid environment in which gadgets, mechanisms, and procedures synergize to propel ingenuity, efficacy, and the genesis of worth.

A successful IoT Enterprise Architecture (EA) requires a balance between innovation and management. The right architecture must support connectivity between IoT devices, sensors, and systems while maintaining security and compliance measures. EA professionals must ensure that they select the right platforms, address governance and data management issues, and enable integration with existing IT systems to create a seamless and effective IoT architecture. Companies that successfully implement an IoT architecture must address the inherent challenges of data security and privacy, scalability, and the complexity of ensuring connectivity between devices and systems. EA professionals must understand complex issues and work closely with business stakeholders to develop robust solutions that address these concerns while improving the overall enterprise architecture design [1].

[*]Corresponding author. Email: m.hayery@itrc.ac.ir

In this paper, we review the concepts of Internet of Things, Industrial Internet of Things (IIoT) and Organizational Architecture, and then study a series of works related to the integration of IoT and Organizational Architecture and existing challenges. Finally, we examine the results of the integration to improve processes in the IIoT.

## 2. Background

### 2.1. Internet of Things

"Internet of Things" or IoT for short is widely used in industry and society today and will continue to develop for many years. Various IoT applications and services have used IoT techniques to provide capabilities that were not possible a few years ago. "Internet of Things" includes the connection of physical entities ("things") using information technology systems and through networks. The basis of the "Internet of Things" is electronic devices that interact with the physical world. For example, sensors collect information about the physical world, while actuators can act on physical entities and, in other words, influence them. The Internet of Things is one of the 10 technologies that will transform the global economy by 2025 [2].

We can consider a three-layer structure among the different structures of the Internet of Things, as seen in the overview in Figure 1.

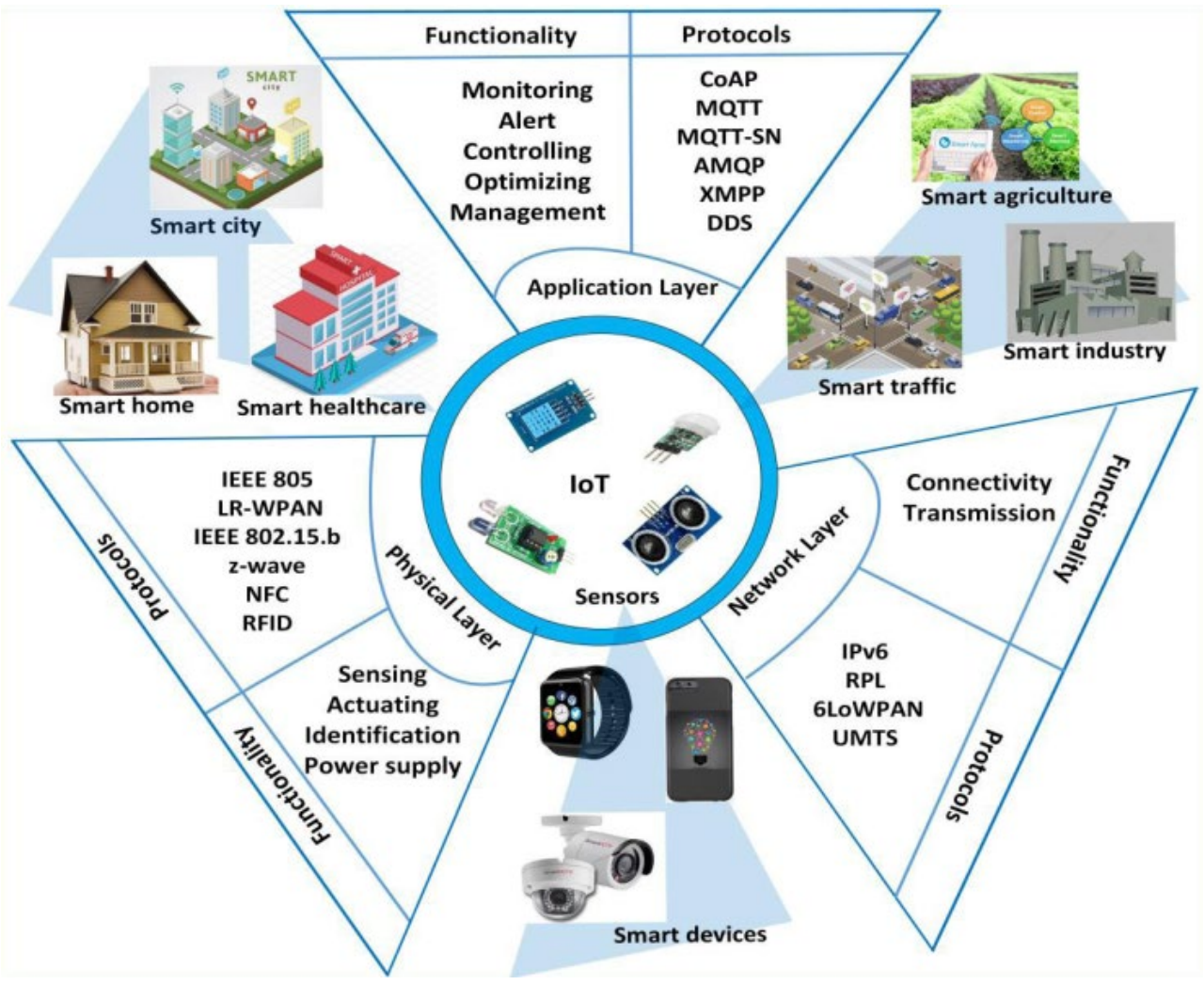

**Figure 1**. An overview of IoT, architecture, functionalities, enabling technologies, and applications [3]

In relation to figure 1, Table 1 can be considered:

Table 1. Layers and Functionality

| Layer | Functionality |
| --- | --- |
| **Physical** | • Sensing<br>• Actuating<br>• Identification<br>• Power supply |
| **Network** | • Connectivity<br>• Transmission |
| **Application** | • Monitoring<br>• Alert<br>• Controlling<br>• Optimizing<br>• Management |

### 2.2. Industrial Internet of Things

Industrial Internet of Things (IIoT) is a set of tools and applications that allow large companies to create an end-to-end connected environment from the core to the edge. It also encompasses traditional physical infrastructure like shipping containers and logistics trucks to gather data, react to events, and make smarter decisions with the help of smart devices. It is an expansion of the IoT, which has numerous consumer sector applications [3].

The integration of information technology (IT) and operational technology (OT) drives IIoT. It is a matrix of networks linking devices and equipment, gathering data via sensor technologies, analyzing it, and integrating it directly into platforms as a service. IIoT will herald a new age of industrial use cases with many opportunities for economic expansion.

IIoT collects a vast amount of field data from the factory floor, transmits it via connection nodes, analyzes it on servers, and transforms the information into actionable insights on a cloud platform. This encourages businesses to make better decisions for their specific markets and target audiences. In other words, IIoT is a system that connects edge devices, such as actuators, sensors, controllers, connection switches, gateways, and industrial personal computers (IPC), to the cloud [3].

Regarding the difference between IIoT and IoT, it can be stated that failure of IIoT can have catastrophic consequences and create high-risk and potentially life-threatening situations, while failure of other IoT devices may cause inconvenience, but usually it does not create an emergency [4] [5].

Differences between the Internet of Things and IIoT is shown in Table 2 [4] [6].

Table 2. Differences between IoT and IIoT

| Perspective | IoT | IIoT |
| --- | --- | --- |
| **System size** | Small-to-medium | Medium -to- large |
| **Usage** | Optimize consumption | Maximum efficiency |
| **Use cases** | Personal use | Productions and business |
| **Reliability** | Flexible | Low latency |
| **Automation** | Limited | No human intervention |
| **Failure(operations)** | Low risk | High risk |

## 2.3. Enterprise architecture

Enterprise architecture (EA) is a discipline for proactively and holistically leading enterprise responses to disruptive forces by identifying and analyzing the execution of change toward desired business vision and outcomes. EA delivers value by presenting business and IT leaders with signature-ready recommendations for adjusting policies and projects to achieve targeted business outcomes that capitalize on relevant business disruptions [4].

Description of an enterprise’s entire set of information systems: how they are configured, how they are integrated, how they interface to the external environment at the enterprise’s boundary, how they are operated to support the enterprise mission, and how they contribute to the enterprise’s overall security posture [5].

## 2.4. Enterprise architecture framework

An enterprise architecture framework (or simply EA framework) is the collection of processes, templates and tools that software teams use to plan and build large, enterprise-grade application architecture systems. Alongside an enterprise architecture's conceptual blueprint, the specific purpose of a framework is to help architects, designers and engineers understand the logical structure and component relationships that define that system [7].

# 3. Related work

This section will outline some of the research projects that have been undertaken to connect IIoT and IoT with EA. Numerous studies are being conducted to enable the integration of IoT layers within a comprehensive and intelligent enterprise architecture, facilitating effective communication between the IoT layer and other layers as the IoT domain expands.

Cheng Chen [8] delves into the strategy of implementing IoT in managing digital transmission within enterprises. This approach also has the potential to enhance productivity as a response to labor shortages. Crucially, the widespread adoption of Internet of Things technology has given rise to numerous emerging industries. The study's ultimate aim is to offer a more practical blueprint for the technical and management aspects of applying IoT within enterprises, serving as a valuable reference for industries. In [9] a study aimed at creating an EA framework using IoT technology for the gasoline distribution monitoring system in an energy company has been conducted to deal with some challenges. In this study, through observation and interview, relevant data has been collected and an EA plan has been proposed, which also includes IoT, which promises to effectively solve these distribution issues. In [10], research addresses enterprise information security management amidst global informatization, aiming to popularize modern IoT technology. The study designs an IoT-based platform for enterprise management, encompassing IoT data mining, equipment and key management, and databases. Comprehensive tests demonstrate the platform's stability and efficiency, showcasing its ability to meet enterprise management needs. Developed within an AI context, this work sets a precedent for utilizing technology to enhance enterprise information security management. Evaluating enterprise management performance is vital, yet current models face issues like high eigenvalues and low accuracy. In [11], the authors introduce an improved evaluation model for IoT networks. Using the balanced scorecard theory, it establishes an enterprise management performance index system within the IoT framework. This model achieves lower eigenvalues, maintains accuracy over 95%, and significantly speeds up the evaluation process, offering a practical approach for enterprise management performance assessment in IoT networks.

The growth of IoT has spurred the development of the IIoT for industrial applications. Despite its potential benefits, the vulnerability of IoT to cyber-attacks necessitates robust security measures. The wide-scale implementation of IIoT introduces a greater security risk compared to its advantages. This comprehensive survey focuses on the integrity of industrial IoT systems, explores existing security approaches for key industrial applications, and classifies attacks and potential security solutions based on IoT's layered architecture [12].

In competitive markets, successful Enterprise Resource Planning (ERP) implementation can be augmented through Internet of Things (IoT) integration. The authors in [13] investigate the IoT-ERP dynamic, exploring challenges, applications, architecture, and open issues. Analysis of recent IoT-related articles showcases IoT's uniqueness and its ERP impact. IoT-connected sensors and devices autonomously manage cloud-stored data through ERP, reducing human intervention. Challenges and opportunities arising from ERP-IoT-cloud convergence are discussed. Yoshimasa Masuda in [14] explores Digital its evolution, spanning Cloud, Mobile IT, and specific applications like Big Data and IoT. It introduces and assesses EA frameworks such as TOGAF, FEAF, etc., in relation to Cloud/Mobile IT integration. Addressing challenges in digital transformation and enterprise architecture, it offers solutions under the "Digital Enterprise Architecture" umbrella. Additionally, a Strategic Architecture framework aligned with Digital IT strategies is presented as the basis for Digital Enterprise Architecture.

## 4. Integration of IoT and EA to improve processes in the Industrial Internet of Things

The synergy between IoT and enterprise architecture can bring about significant benefits, creating a harmonious interplay that enhances operational efficiency, innovation, and decision-making within organizations and Industries. But as mentioned, there are challenges in this field, including challenges related to security. For example, there is a threat that promoting IoT in EA due to their large contribution to employment, without satisfactory decisions for security may result in a trade-off between quantity and the security of EA [15].

On the other hand, as large amounts of data are generated by the Internet of Things, enterprise architects must design systems capable of collecting, storing, and analyzing data to support business functions and achieve organizational goals [16].

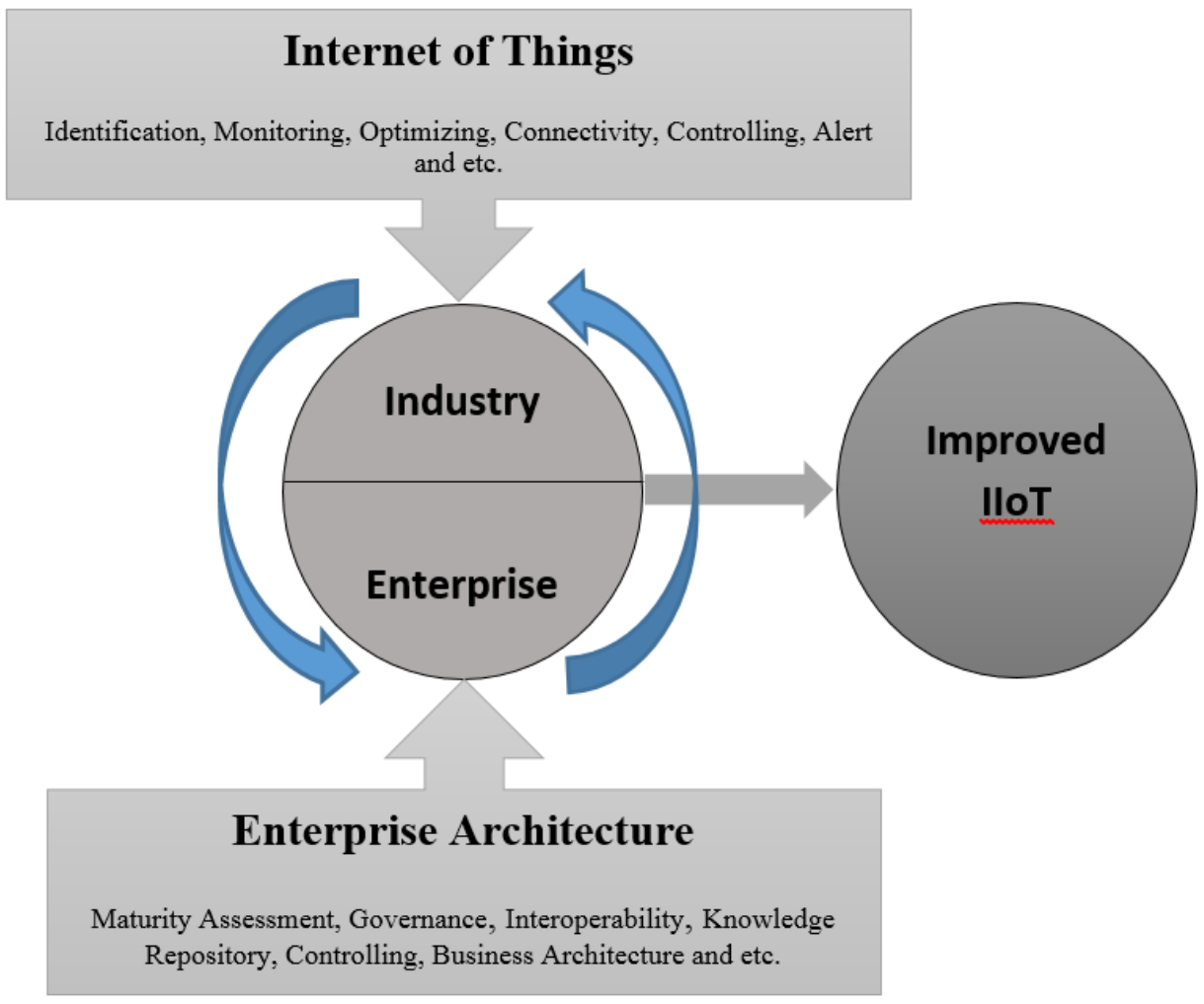

**Figure 2.** A simple structure of the combination of IoT, and EA

Delving deeper into this synergy, the upcoming sections A and B examine how IoT enhances enterprise architecture and vice versa, revealing how these technologies amplify each other.

### 4.1. The Improvement of Enterprise Architecture by the IoT

(i) Data-Driven Decision-Making: IoT produces an extensive volume of up-to-the-minute data derived from many origins, including sensors, machines, and devices. This information can be used to make better strategic decisions and improve how businesses operate. Professionals who plan and create systems can make sure that data from the IoT works smoothly with analysis tools. This helps decision-makers get helpful information for making intelligent choices.

(ii) Optimized Resource Management: IoT sensors possess the capacity to oversee and govern the use of vital assets, including energy, machinery, and inventory. Enterprise architects can create systems that use IoT data to improve resource allocation, reduce waste, and enhance sustainability efforts.

(iii) Enhanced Customer Experiences: IoT-enabled devices can amass client information and inclinations, allowing establishments to deliver customized encounters. Professionals in the field of enterprise architecture have the expertise to create systems that use data from the IoT. These systems are designed to personalize products, services, and interactions for individual customers. As a result, this approach leads to increased customer satisfaction and stronger customer loyalty.

(iv) Streamlined Operations: IoT gadgets can autonomously optimize and refine diverse operational procedures. Enterprise architects can integrate IoT solutions to automate inventory management, predictive maintenance, and supply chain optimization.

(v) Real-time Monitoring and Control: IoT facilitates the contemporaneous surveillance and distant manipulation of operational procedures and tangible resources. Enterprise architects hold the capability to strategize the development of frameworks that empower the real-time supervision of essential operations, affording rapid reactions to anomalies and the reduction of operational downtimes.

(vi) Innovation and New Revenue Streams: IoT unlocks opportunities for pioneering business strategies and income generation channels. Enterprise architects may investigate IoT integration to develop intelligent products that enhance customer value and create new revenue streams.

### 4.2. Enterprise Architecture Enhancing IoT

(i) Scalability and Flexibility: Enterprise architectural tenets steer the development of IoT frameworks, ensuring their adaptability and scalability. Architects rigorously verify that IoT solutions are poised for expansion, proficient in managing augmented data loads, and flexible in response to dynamic business demands.

(ii) Interoperability: The core objective of enterprise architects lies in the assurance of unobstructed interoperation across a spectrum of information systems and technological frameworks. In the context of IoT, the goal is to create solutions that enable various

IoT devices and platforms to communicate effectively, preventing data isolation and improving data sharing.

(iii) Security and Privacy: Enterprise architecture prominently prioritizes security and privacy concerns. Architects may enact security best practices in IoT solutions by enforcing robust authentication, encryption, and access controls to safeguard data and IoT devices.

(iv) Data Management and Integration: Enterprise architects are proficient in formulating data management strategies. Professionals can develop data integration frameworks to streamline the processing and analysis of IoT-generated data, enabling organizations to extract valuable insights.

(v) User-Centric Design: Enterprise architects place a paramount emphasis on design principles that revolve around the end-user experience. They can ensure that IoT interfaces and applications deliver user-friendly experiences, thereby optimizing user interaction with IoT systems and facilitating the extraction of valuable data.

(vi) Regulatory Compliance: Enterprise architecture integrates elements of regulatory compliance into its framework. Professionals who design IoT solutions are crucial in ensuring these systems follow data protection and privacy rules, helping organizations steer clear of legal issues.

## 5. Conclusion

The integration of Internet of Things and Enterprise Architecture can have many benefits, including improved decision-making, increased efficiency, reduced costs, improved customer service and new revenue opportunities. IoT devices, when appropriately utilized, can make work less demanding for businesses and give helpful arrangements for clients. EA surveys the ways in which IoT design can offer assistance a company move forward its frameworks or what it offers to clients. IoT may have to be consolidate edge computing situations, and with EA, a company can explore how to present this kind of setup without compromising security. However, alongside these advantages, the integration of these two technologies will also create challenges. These challenges will be more problematic when the basic infrastructure is not properly provided for the integration of the two technologies. These challenges can be technological and non-technological. For example, when the management of an industry wants to use the Internet of Things in its production sector, this mindset may be raised among the employees of the production sector that the organization no longer needs them, and therefore there will be dissatisfaction at the specific level of the organization, which may cause unpleasant consequences in the future. On the other hand, by aligning these findings with the principles of enterprise architecture, it becomes evident that addressing security challenges within the IoT/IIoT landscape is crucial to ensure a resilient and protected digital transformation for industries. So considering security solution is very critical. Each technology will have its vulnerabilities. And, of course, solutions have been considered for addressing them. However, will these solutions remain applicable in the new environment post-integration? The answer to this question is very important. A suitable answer in this context can be the creation of an information security management system (ISMS) at the organization level.